\documentclass{article}%
\usepackage{graphicx}
\usepackage{amsmath}
\usepackage{amsfonts}
\usepackage{upgreek}
\usepackage{cite}
\usepackage{hyperref}
\usepackage{amssymb}%
\providecommand{\U}[1]{\protect\rule{.1in}{.1in}}

\begin{document}

\author{Antony Valentini\\Augustus College}

\begin{center}
{\LARGE Flavour mixing anomalies and the Born rule}

\bigskip

\bigskip

Antony Valentini\footnote{a.valentini@imperial.ac.uk}

\textit{Abdus Salam Centre for Theoretical Physics, Imperial College London,}

\textit{Prince Consort Road, London SW7 2AZ, United Kingdom}

\bigskip

\bigskip
\end{center}

We argue that reports of flavour mixing anomalies may signal a violation of
the Born rule. For two-state systems, we extend Bell's hidden-variables model
to nonequilibrium distributions, yielding a series of corrections to quantum
theory. Applying the model to neutrinos, in a two-flavour approximation, we
derive one- and two-parameter corrections to oscillation probabilities,
including anomalous frequencies given by integer multiples of the quantum
frequency. Depending on the underlying mechanism, the corrections can be
contingencies that vary from one experiment to another, which may explain some
of the reported inconsistencies in the data. Some preliminary data fits are
discussed. We also consider quark flavour mixing, and show that a variation of
Born violations across different experiments can generate an apparent
non-unitarity of the CKM matrix, as well as other CKM anomalies. We briefly
consider three theoretical mechanisms that may render the Born rule unstable
at relevant energy scales.

\bigskip

\bigskip

\bigskip

\bigskip

\bigskip

\bigskip

\bigskip

\bigskip

\bigskip

\bigskip

\bigskip

\bigskip

\bigskip

\bigskip

\section{Introduction}

There are long-standing appearance and disappearance anomalies in neutrino
flavour oscillations, including reported inconsistencies between different
experiments, whose explanation in terms of a light sterile neutrino has
recently been largely ruled out \cite{STEREO23,MicroB25,KATRIN25}. There are
also hints of anomalies in quark flavour mixing, in particular a non-unitarity
of the Cabibbo-Kobayashi-Maskawa (CKM) matrix \cite{Criv22,Criv23,Criv24,PDG
2024}, as well as inconsistent results for the matrix-element magnitude
$\left\vert V_{us}\right\vert $ across different datasets \cite{Criv23,PDG
2024,Kirk26}. There have been many attempts to explain these anomalies by
means of various extensions of the standard model of particle physics, usually
invoking new types of particles or novel interactions, for both the neutrino
\cite{G09,KMS11,GL11,Conrad13,LM16,Carena17,A18,D22,HKZ24} and the CKM
\cite{Criv22,Criv23,Criv24,Ciri24} anomalies. Models with Lorentz violations
have also been developed \cite{KM04a,KM04b,DK12}. In this paper, we propose
that flavour mixing anomalies could be explained by a breakdown of the Born
probability rule. Furthermore, the available datasets provide a novel
opportunity to test the Born rule in high-energy physics \cite{VV3}.

To proceed, we require models of possible Born violations. These arise, in
fact, as a natural extension of hidden-variables theories. For example, in de
Broglie-Bohm pilot-wave theory
\cite{deB28,BV09,B52a,B52b,Holl93,EMP25,Oldo25,Pop25,OREP}, where a system
with wave function $\psi(q,t)$ has an evolving configuration $q(t)$, we obtain
the same statistical predictions as quantum mechanics for ensembles with a
Born-rule distribution $\rho(q,t)=\left\vert \psi(q,t)\right\vert ^{2}$. In
pilot-wave theory, however, the Born rule merely describes a state of
statistical quantum equilibrium (analogous to classical thermal equilibrium),
which arises by dynamical relaxation
\cite{AV91a,VW05,Colin12,TRV12,ACV14,AV20}. The theory also allows us to
consider non-Born or quantum nonequilibrium distributions $\rho(q,t)\neq
\left\vert \psi(q,t)\right\vert ^{2}$, for which we obtain statistical
deviations from quantum mechanics \cite{AV91b,AV92,AV96,AV02a,EMP25,OREP}.
Such deviations, which may have existed in the early universe, could be
observable today in the cosmic microwave background
\cite{AV07,AV10,CV13,CV15,CV16,VPV19} or in cosmological relic particles
\cite{AV07,UV15,UV20}. On this view, the physics we see today is only a
special case of a wider physics in which the Born rule is broken
\cite{AV09,Pop25,AnnFond24}.

The same reasoning holds for any deterministic hidden-variables theory, where
outcomes of quantum measurements are determined by hidden parameters $\lambda
$. Over an ensemble of similar experiments, a quantum equilibrium distribution
$\rho_{\mathrm{QT}}(\lambda)$ will reproduce quantum-theoretical or Born-rule
expectation values $\left\langle \omega\right\rangle _{\mathrm{QT}}$ for
quantum observables $\omega$, whereas more general quantum nonequilibrium
distributions $\rho(\lambda)\neq\rho_{\mathrm{QT}}(\lambda)$ will break the
Born rule and yield anomalous expectation values $\left\langle \omega
\right\rangle \neq\left\langle \omega\right\rangle _{\mathrm{QT}}$
\cite{AV02b,AV02c,AV04,AV07}. Among other phenomena, this will result in
statistical nonlocal signalling \cite{AV02b,AV02c}, deviations from Malus' law
for photon polarisations \cite{AV04}, and anomalous probabilities for neutrino
oscillations \cite{AV07}. More recently, such Born-rule violations have been
explored for spin and polarisation measurements, as well as for differential
scattering cross sections, at high-energy colliders \cite{AnnFond24,VV1,VV2}.

It is widely thought that neutrinos may point to new physics beyond the
standard model. One reason is the mystery of tiny but non-zero neutrino
masses, which seem to have no natural explanation in terms of the standard
Higgs mechanism. Another is the apparent arbitrariness in the elements of the
Pontecorvo--Maki--Nakagawa--Sakata (PMNS) mixing matrix, whose values are not
fixed by known physics and must instead be determined experimentally.
Presumably, some unknown deeper physics would explain the neutrino masses as
well as the entries in the mixing matrix. Similarly, quark flavour mixing is
determined by the CKM matrix, whose entries are again not fixed by known
physics and must be measured experimentally. It then seems plausible that
flavour mixing generally may provide a portal to new physics beyond the
standard model. Such new physics is widely assumed to take the form of new
particles or new interactions, with quantum mechanics itself taken for
granted. However, high-energy physics beyond the standard model could just as
well include effects outside the domain of the standard quantum formalism
\cite{Chou23}---such as corrections to the Born rule \cite{AnnFond24,VV1,VV2}.

Previous work has already considered neutrino oscillations as probes of
quantum mechanics and of the Born rule. Neutrino oscillation data from the
MINOS experiment has been used to test the Leggett-Garg inequality, finding a
violation at more than $6\sigma$ significance and over a distance of
$735\,\mathrm{km}$ \cite{KLG16}. Similar results were obtained with data from
the Daya Bay experiment \cite{FC17}. Violations of the Leggett-Garg inequality
are sometimes presented as conflicting with realism and hidden variables. In
fact, they conflict only with certain kinds of hidden-variables models, in
which measurements are noninvasive, but are entirely consistent with broader
models such as pilot-wave theory \cite{HHSW92}. Some authors
\cite{JC05,Bassi13a,Bassi13b} have considered how neutrino oscillations might
be employed as probes of dynamical wave function collapse \cite{Pearle24}
(though it seems the effects are too small to be observed). More recent work
\cite{Minic21} shows that oscillation data for atmospheric neutrinos can
constrain a nonlinear extension of quantum mechanics \cite{Minic02}, based on
a generalised Hamiltonian dynamics \cite{Nambu73}, which predicts an overall
suppression of the oscillation probability. Finally, it has been argued
\cite{Huber22} that oscillation data from the JUNO experiment will provide a
test of Born violations associated with triple-path interference, as permitted
by generalised quantum measure theory \cite{Sorkin94}, where JUNO is sensitive
to interference between shorter- and longer-wavelength amplitudes
(`atmospheric' and `solar' oscillations respectively) \cite{Huber20,JUNO26a}.

In this paper, we explore how flavour mixing anomalies may provide signals of
Born violations arising from nonequilibrium hidden-variables theories. In
Section 2, we discuss Born violations for general two-state systems. We employ
the Bell model, with a hidden unit vector in Bloch space, suitably generalised
to nonequilibrium distributions. We derive corrections to the Born rule in the
form of a power series. We note that, depending on the origin of the
nonequilibrium distribution, the corrections may vary from one experiment to
another. In Section 3, we apply these results to neutrinos. Working in a
two-flavour approximation, we derive one- and two-parameter corrections to
oscillation probabilities. We show how nonequilibrium generates anomalous
oscillation frequencies, which are integer multiples of the usual quantum
frequency. We also discuss some preliminary data fits. In Section 4, we
consider quark flavour mixing. We show how a variation of Born-rule
corrections across different experiments can generate an apparent
non-unitarity of the CKM matrix, as well as inconsistencies in measured values
of individual matrix elements. Finally, in Section 5, we briefly discuss three
mechanisms whereby the Born rule could become unstable at relevant energies.
We conclude with suggestions for future work, in particular a reappraisal of
the wide-ranging and frequently contradictory data on flavour mixing.

\section{Born violations for two-state systems}

We begin by reviewing a general formalism for Born violations in two-state
systems \cite{AV04,AV07}, illustrated with a simple hidden-variables model
proposed by Bell \cite{Bell66,Mermin93,VV1}. We then employ a simplifying
assumption to derive Born-rule corrections as a power series. In principle,
the corrections can be contingencies that vary across different experiments.

\subsection{Hidden variables and two-state systems}

In general, a two-state quantum system has observables $\hat{\sigma
}=\mathbf{m}\cdot\boldsymbol{\hat{\upsigma}}$ with eigenvalues $\sigma=\pm1$,
where $\boldsymbol{\hat{\upsigma}}$ is the Pauli spin operator and $\mathbf{m}$
is a unit vector on the Bloch sphere. An ensemble of such systems has a
density operator $\hat{\rho}$. If we measure $\hat{\sigma}$ over the ensemble,
the quantum-theoretical expectation value is given by%
\begin{equation}
E_{\mathrm{QT}}(\mathbf{m})\equiv\left\langle \mathbf{m}\cdot\boldsymbol{\hat
{\upsigma}}\right\rangle =\mathrm{Tr}\left[  \hat{\rho}\left(  \mathbf{m}%
\cdot\boldsymbol{\hat{\upsigma}}\right)  \right]  =\mathbf{m}\cdot
\mathbf{P}_{\mathrm{QT}}\mathbf{\ ,}%
\end{equation}
where%
\begin{equation}
\mathbf{P}_{\mathrm{QT}}=\langle\boldsymbol{\hat{\upsigma}}\rangle
=\mathrm{Tr}(\hat{\rho}\boldsymbol{\hat{\upsigma}})
\end{equation}
is the (quantum) average polarisation. If we consider a measurement for an
individual system, the Born-rule probability for the outcome $\sigma=+1$ is
$p_{\mathrm{QT}}^{+}=\frac{1}{2}\left(  1+E_{\mathrm{QT}}\right)  $ or%
\begin{equation}
p_{\mathrm{QT}}^{+}(\mathbf{m})=\frac{1}{2}\left(  1+\mathbf{m}\cdot
\mathbf{P}_{\mathrm{QT}}\right)  =\frac{1}{2}\left(  1+P_{\mathrm{QT}}%
\cos\theta\right)  \ , \label{Malus_general}%
\end{equation}
where $\theta$ is the angle between the measurement axis $\mathbf{m}$ and the
mean polarisation $\mathbf{P}_{\mathrm{QT}}$.

If we consider quantum spin observables, for particles of spin 1/2, the
outcomes $\sigma=\pm1$ indicate spin up or down a spatial axis $\mathbf{m}$
(in units $\hbar/2$). Here we shall be concerned, not with spin, but with
fermionic flavour observables (for neutrinos and quarks).

In a deterministic hidden-variables theory, unknown parameters $\lambda$
determine the outcomes of quantum measurements, where $\lambda$ are defined at
the time of preparation of the initial quantum state. For a two-state system,
and for a given measurement axis $\mathbf{m}$, the theory provides a mapping%
\begin{equation}
\sigma=\sigma\left(  \mathbf{m},\lambda\right)  \label{map}%
\end{equation}
from $\lambda$ to outcomes $\sigma=\pm1$.\footnote{More generally, for an
experiment with apparatus settings $M$, a hidden-variables theory provides a
mapping $\omega=\omega(M,\lambda)$ from initial values $\lambda$ to final
outcomes $\omega$ (eigenvalues of the relevant quantum observable $\hat
{\omega}$).} For measurements performed over an ensemble of systems, with
fixed axis $\mathbf{m}$, the outcomes $\sigma=\pm1$ generally vary from one
system to the next, and this is explained by the hidden variables $\lambda$
generally varying from one system to the next. To obtain agreement with
quantum theory, there must be a specific distribution $\rho_{\mathrm{QT}%
}(\lambda)$ for which we obtain the quantum-theoretical expectation value%
\begin{equation}
E_{\mathrm{QT}}(\mathbf{m})=\left\langle \sigma\left(  \mathbf{m}%
,\lambda\right)  \right\rangle _{\mathrm{QT}}=\int d\lambda\ \rho
_{\mathrm{QT}}(\lambda)\sigma\left(  \mathbf{m},\lambda\right)  =\mathbf{m}%
\cdot\mathbf{P}_{\mathrm{QT}} \label{E_QT2}%
\end{equation}
(where $\int d\lambda$ is understood as a generalised sum, in case $\lambda$
is discrete).

Once such a theory has been constructed, we may just as well consider more
general distributions $\rho(\lambda)\neq\rho_{\mathrm{QT}}(\lambda)$, for
which the expectation value%
\[
E(\mathbf{m})=\left\langle \sigma\left(  \mathbf{m},\lambda\right)
\right\rangle =\int d\lambda\ \rho(\lambda)\sigma\left(  \mathbf{m}%
,\lambda\right)
\]
will generally be unequal to $E_{\mathrm{QT}}(\mathbf{m})$, and where in fact
$E(\mathbf{m})$ need not take the linear form $\mathbf{m}\cdot\mathbf{P}$ for
any fixed $\mathbf{P}$. The probability%
\begin{equation}
p^{+}(\mathbf{m})=\frac{1}{2}\left(  1+E(\mathbf{m})\right)  \label{p+}%
\end{equation}
will then deviate from the Born-rule result (\ref{Malus_general})
\cite{AV04,AV07}.

Thus, while a hidden-variables theory with an assumed distribution
$\rho_{\mathrm{QT}}(\lambda)$ can account for quantum statistics, as a matter
of principle the theory also permits more general distributions $\rho
(\lambda)\neq\rho_{\mathrm{QT}}(\lambda)$, which yield new physics beyond the
quantum formalism where the Born rule is violated \cite{AV02b,AV02c,AV04,AV07}%
. A well-developed example is provided by de Broglie-Bohm pilot-wave theory
\cite{deB28,BV09,B52a,B52b,Holl93,EMP25,Oldo25,Pop25,OREP}, in which the
outcomes of quantum measurements are determined by an initial (hidden)
configuration $q(0)$ together with the initial wave function $\psi(q,0)$. For
an ensemble of experiments with fixed $\psi(q,0)$, and fixed apparatus
settings, in effect $\lambda=q(0)$ and $\rho_{\mathrm{QT}}(\lambda)$ is
specified by the configuration-space Born rule $\rho_{\mathrm{QT}%
}(q,0)=\left\vert \psi(q,0)\right\vert ^{2}$. In this state of quantum
equilibrium, we obtain empirical agreement with quantum theory. However, more
general quantum nonequilibrium distributions $\rho(q,0)\neq\left\vert
\psi(q,0)\right\vert ^{2}$ give rise to new physics with Born violations
\cite{AV91a,AV91b,AV92,AV96,AV02a,VW05,AV07,AV10,CV13,CV15,VPV19,UV15,UV20,AV20,EMP25,Pop25,OREP}%
. In a deterministic hidden-variables theory, quantum theory and the Born rule
are only special cases of a wider nonequilibrium physics.

We could consider a model-independent parameterisation of Born-rule violating
probabilities $p^{+}(\mathbf{m})$, by means of a simple spherical harmonic
expansion on the Bloch sphere \cite{AnnFond24},%
\begin{equation}
p^{+}(\theta,\phi)=\sum_{l=0}^{\infty}\sum_{m=-l}^{+l}b_{lm}Y_{lm}(\theta
,\phi)\ , \label{sphhar}%
\end{equation}
where $\mathbf{P}_{\mathrm{QT}}$ points along $+z$ and $\mathbf{m}$ is
specified by angular coordinates $(\theta,\phi)$.\footnote{Since $p^{+}$ is
real, we require $b_{lm}^{\ast}=(-1)^{m}b_{l(-m)}$.} The Born-rule expression
(\ref{Malus_general}) has a simple dipole term and non-zero coefficients%
\begin{equation}
(b_{00})_{\mathrm{QT}}=\sqrt{\pi}\ ,\ (b_{10})_{\mathrm{QT}}=P_{\mathrm{QT}%
}\sqrt{\pi/3}\ .
\end{equation}
A Born-rule violating probability $p^{+}$ can include higher multipoles.

Born violations can also be parameterised by nonlinear expectation values
\cite{AV07},%
\begin{equation}
E(\mathbf{m})=\epsilon+P_{i}m_{i}+Q_{ij}m_{i}m_{j}+R_{ijk}m_{i}m_{j}m_{k}+...
\label{Enonlin}%
\end{equation}
(summing over repeated indices), where in general $P_{i}\neq(P_{i}%
)_{\mathrm{QT}}$. In quantum theory, the parameters $\epsilon$, $P_{i}$,
$Q_{ij}$, $R_{ijk}$, ... vanish except for $P_{i}=(P_{i})_{\mathrm{QT}}$.
Linearity of $E(\mathbf{m})$ is in fact equivalent to additivity of
expectation values for arbitrary non-commuting observables $\hat{\sigma
}=\mathbf{m}\cdot\boldsymbol{\hat{\upsigma}}$ and $\hat{\sigma}^{\prime
}=\mathbf{m}^{\prime}\cdot\boldsymbol{\hat{\upsigma}}$ (with $\mathbf{m}%
^{\prime}\neq\mathbf{m}$), which breaks down for nonequilibrium ensembles of
hidden variables \cite{AV04}.

\subsection{The Bell model}

To proceed, it will be convenient to consider a specific hidden-variables
model, proposed by Bell, for two-state systems with a pure quantum state
$\left\vert \psi\right\rangle $ (for which $P_{\mathrm{QT}}=1$)
\cite{Bell66,Mermin93,VV1}.\footnote{The model can be extended to mixed states
by applying the original model to relevant pure sub-ensembles.} In the Bell
model, for an individual system, the outcome $\sigma=\pm1$ (of a quantum
measurement of $\hat{\sigma}=\mathbf{m}\cdot\boldsymbol{\hat{\upsigma}}$) is
determined by a hidden unit vector $\boldsymbol{\uplambda}$ according to the
mapping\footnote{We may ignore cases with $(\boldsymbol{\uplambda}%
+\mathbf{P}^{\mathrm{QT}})\cdot\mathbf{m}=0$, which form a set of measure
zero.}%
\begin{equation}
\sigma=\sigma\left(  \mathbf{m},\boldsymbol{\uplambda}\right)  ={\Huge \{}%
\begin{array}
[c]{c}%
+1\ ,\ \ \ \mathrm{if}\ (\boldsymbol{\uplambda}+\mathbf{P}_{\mathrm{QT}}%
)\cdot\mathbf{m}>0\\
-1\ ,\ \ \ \mathrm{if}\ (\boldsymbol{\uplambda}+\mathbf{P}_{\mathrm{QT}}%
)\cdot\mathbf{m}<0
\end{array}
\ . \label{Bell map}%
\end{equation}
The model is illustrated in Fig. 1. Referring to the unit sphere in Bloch
space, the surface area $A_{-}$ (shaded) corresponds to vectors
$\boldsymbol{\uplambda}$ for which $(\boldsymbol{\uplambda}+\mathbf{P}%
_{\mathrm{QT}})\cdot\mathbf{m}<0$, yielding outcomes $\sigma=-1$, while the
remaining surface area $A_{+}$ yields $\sigma=+1$, where it is readily shown
that%
\begin{equation}
A_{\pm}=2\pi(1\pm\cos\theta)\,. \label{As}%
\end{equation}
%

\begin{figure}[ptb]
\centering
\includegraphics[
height=2.8228in,
width=2.9122in
]
{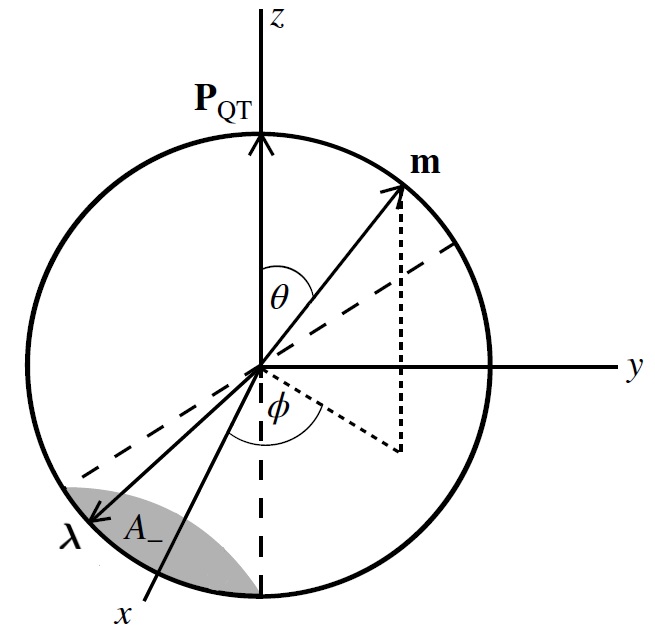}%
\caption{The Bell hidden-variables model of a two-state system. (Figure
reproduced from Ref. \cite{VV1}.)}
\end{figure}

For a pure quantum ensemble, $\boldsymbol{\uplambda}$ generally varies from one
system to another. The uniform probability density%
\begin{equation}
\rho_{\mathrm{QT}}(\boldsymbol{\uplambda})=\frac{1}{4\pi} \label{rho_eq}%
\end{equation}
(defined with respect to the area element $d\Omega$) yields the Born-rule
outcome probability%
\begin{equation}
p_{\mathrm{QT}}^{+}(\mathbf{m})=\int_{A_{+}}d\Omega\ \rho_{\mathrm{QT}%
}(\boldsymbol{\uplambda})=\frac{1}{4\pi}A_{+}=\frac{1}{2}(1+\cos\theta)
\label{Born+}%
\end{equation}
for $\sigma=+1$ (with $P_{\mathrm{QT}}=1$), corresponding to a linear
expectation value%
\begin{equation}
E_{\mathrm{QT}}(\mathbf{m})=\int d\Omega\ \rho_{\mathrm{QT}}%
(\boldsymbol{\uplambda})\sigma\left(  \mathbf{m},\boldsymbol{\uplambda}\right)
=\cos\theta=\mathbf{m}\cdot\mathbf{P}_{\mathrm{QT}}\,.
\end{equation}
For a nonequilibrium or non-uniform density%
\begin{equation}
\rho(\boldsymbol{\uplambda})\neq\rho_{\mathrm{QT}}(\boldsymbol{\uplambda})\,,
\label{rho_noneq}%
\end{equation}
in general the outcome probability%
\begin{equation}
p^{+}(\mathbf{m})=\int_{A_{+}}d\Omega\ \rho(\boldsymbol{\uplambda})
\label{pnoneq}%
\end{equation}
will deviate from $p_{\mathrm{QT}}^{+}(\mathbf{m})$, and the expectation value%
\begin{equation}
E(\mathbf{m})=\int d\Omega\ \rho(\boldsymbol{\uplambda})\sigma\left(
\mathbf{m},\boldsymbol{\uplambda}\right)  \label{E_Bell}%
\end{equation}
will not be linear in $\mathbf{m}$.

From the mapping (\ref{Bell map}), individual outcomes obey the symmetry
$\sigma\left(  -\mathbf{m},\boldsymbol{\uplambda}\right)  =-\sigma\left(
\mathbf{m},\boldsymbol{\uplambda}\right)  $. General expectation values
(\ref{E_Bell}) are then subject to the constraint%
\begin{equation}
E(-\mathbf{m})=-E(\mathbf{m})\,. \label{symmE}%
\end{equation}
This will be useful in what follows.

For a given nonequilibrium density $\rho(\boldsymbol{\uplambda})$, we may obtain
the corrected outcome probability $p^{+}(\mathbf{m})$ by evaluating the
integral (\ref{pnoneq}). However, to discuss general deviations from the Born
rule, it will be convenient to work directly with the spherical harmonic
expansion (\ref{sphhar}), imposing basic symmetry restrictions arising from
the Bell model, as well as making a simplifying assumption for $\rho
(\boldsymbol{\uplambda})$, so as to narrow down the possible corrections.

\subsection{Born-rule corrections in a power series}

With reference to the geometry of the Bell model (Fig. 1), if we rotate
$\mathbf{m}$ and $\boldsymbol{\uplambda}$ around the axis $\mathbf{P}%
_{\mathrm{QT}}$, the outcome $\sigma=\pm1$ will be unchanged. Over an
ensemble, if we rotate $\mathbf{m}$ and (each) $\boldsymbol{\uplambda}$ around
the axis $\mathbf{P}_{\mathrm{QT}}$, the areas $A_{\pm}$ will simply rotate
around the axis $\mathbf{P}_{\mathrm{QT}}$, each maintaining the same shape
and magnitude. If we assume for simplicity that the nonequilibrium density
$\rho(\boldsymbol{\uplambda})$ is invariant under rotations around
$\mathbf{P}_{\mathrm{QT}}$, the nonequilibrium outcome probability $p^{+}$
will then also be invariant under such rotations. Taking the $z$-axis along
$\mathbf{P}_{\mathrm{QT}}$, it follows that $p^{+}(\theta,\phi)$ will be
independent of $\phi$.

Our simplifying assumption for $\rho(\boldsymbol{\uplambda})$ then reduces the
spherical harmonic expansion to a Legendre series%
\begin{equation}
p^{+}(x)=\sum_{n=0}^{\infty}\alpha_{n}P_{n}(x)
\end{equation}
on the interval $[-1,1]$, where $x=\cos\theta$ and $P_{n}$ is the $n$th
Legendre polynomial. We may then just as well write $p^{+}(x)$ as a power
series%
\begin{equation}
p^{+}(x)=a_{0}+a_{1}x+a_{2}x^{2}+a_{3}x^{3}+... \label{power}%
\end{equation}
on the interval $[-1,1]$. We may further constrain the series (\ref{power}) by
imposing two general conditions arising from the Bell model.

First, we impose the symmetry (\ref{symmE}) on the expectation value
$E(x)=2p^{+}(x)-1$ or%
\begin{equation}
E(x)=2a_{0}-1+2a_{1}x+2a_{2}x^{2}+2a_{3}x^{3}+\ ...\,.
\end{equation}
In terms of angles, $\mathbf{m}\rightarrow-\mathbf{m}$ corresponds to
$(\theta,\phi)\rightarrow(\pi-\theta,\phi+\pi)$ and $\cos\theta\rightarrow
-\cos\theta$. Thus we impose%
\begin{equation}
E(-x)=-E(x)
\end{equation}
for all $x$, which requires%
\begin{equation}
a_{0}=\frac{1}{2}%
\end{equation}
and%
\begin{equation}
a_{n}=0\,\,\,(n\,\mathrm{even})\,.
\end{equation}
The series (\ref{power}) then reduces to%
\begin{equation}
p^{+}(x)=\frac{1}{2}+a_{1}x+a_{3}x^{3}+a_{5}x^{5}+\ ...\ . \label{power2}%
\end{equation}

Second, from (\ref{As}), the area $A_{+}$ vanishes for $\theta=\pi$ or $x=-1$.
Assuming that $\rho(\boldsymbol{\uplambda})$ is a finite function, so that
isolated points always have zero probability, we may deduce the general
condition%
\begin{equation}
p^{+}(-1)=0\,.
\end{equation}
Similarly, because $A_{-}$ vanishes for $\theta=0$ or $x=1$, we may deduce the
general condition $p^{-}(1)=0$ or%
\begin{equation}
p^{+}(1)=1\,.
\end{equation}
Applying either of these conditions to the series (\ref{power2}) implies the
constraint%
\begin{equation}
a_{1}+a_{3}+a_{5}+...=\frac{1}{2} \label{constr}%
\end{equation}
on the coefficients $a_{n}$ ($n$ odd).

With these assumptions, we obtain a general expectation value%
\begin{equation}
E(x)=2\left(  a_{1}x+a_{3}x^{3}+a_{5}x^{5}+...\right)  \,,
\end{equation}
with only odd terms in $x=\cos\theta=m_{z}$, no constant term, and
coefficients constrained by (\ref{constr}).

The quantum-theoretical result (\ref{Born+}), or%
\begin{equation}
p_{\mathrm{QT}}^{+}(x)=\frac{1}{2}+\frac{1}{2}x\,, \label{model_QT}%
\end{equation}
has $a_{1}=\frac{1}{2}$ and all other coefficients equal to zero (with
expectation value $E_{\mathrm{QT}}(x)=x$).

\subsection{One- and two-parameter corrections}

If we include coefficients up to $a_{3}$ only, the constraint (\ref{constr})
reads $a_{1}+a_{3}=\frac{1}{2}$ and there is only one free parameter. We then
obtain a one-parameter nonequilibrium model%
\begin{equation}
p^{+}(x)=\frac{1}{2}+\left(  \frac{1}{2}-a_{3}\right)  x+a_{3}x^{3}\,,
\label{model_a3_x}%
\end{equation}
or, as a function of $\theta$,%
\begin{equation}
p^{+}(\theta)=\frac{1}{2}+\left(  \frac{1}{2}-a_{3}\right)  \cos\theta
+a_{3}\cos^{3}\theta\,. \label{model_a3}%
\end{equation}
This matches the model studied in Ref. \cite{VV1}, with a parameter
$R_{zzz}=2a_{3}$. To ensure $0\leq p^{a\rightarrow a}\leq1$ for $x$ in the
interval $[-1,1]$, we require%
\begin{equation}
-1/4\leq a_{3}\leq2\ .
\end{equation}

If instead we include coefficients up to $a_{5}$, the constraint
(\ref{constr}) yields a two-parameter nonequilibrium model%
\begin{equation}
p^{+}(\theta)=\frac{1}{2}+\left(  \frac{1}{2}-a_{3}-a_{5}\right)  \cos
\theta+a_{3}\cos^{3}\theta+a_{5}\cos^{5}\theta\,, \label{model_a5}%
\end{equation}
with an additional term $a_{5}\cos^{5}\theta$.

\subsection{Contingent corrections}

Before we apply such models to neutrino oscillations, we should clarify a
basic conceptual point: the coefficients $a_{3}$, $a_{5}$, $...$ need not be
constants of nature, but could vary from one experiment to another.

To see this note that, in the nonequilibrium Bell model, the parameters
$a_{3}$, $a_{5}$, $...$ are determined by the ensemble distribution
$\rho(\boldsymbol{\uplambda})\neq\rho_{\mathrm{QT}}(\boldsymbol{\uplambda})$,
which determines the outcome probability $p^{+}$ by means of (\ref{pnoneq}).
Now, $\rho(\boldsymbol{\uplambda})$ is a distribution over initial conditions
$\boldsymbol{\uplambda}$, defined at the time of preparation of the initial
quantum state. As a matter of principle, $\rho(\boldsymbol{\uplambda})$ could
vary from one experimental setup to another---at different times, or places,
or with different equipment---hence the form of $p^{+}$ and the values of the
parameters $a_{3}$, $a_{5}$, $...$ may similarly vary.

To be clear, in the Bell model, the mapping (\ref{Bell map}) from initial
conditions to outcomes can be regarded as a fixed law of nature, while the
values of $\boldsymbol{\uplambda}$ are contingent initial conditions. We may
draw a simple analogy with the classical kinetic theory of gases, where the
principles of mechanics are fixed laws of nature, while the initial positions
and momenta of gas molecules are contingencies. In thermal equilibrium at
temperature $T$, any given box of gas will obey the same Maxwell distribution
of molecular speeds. In thermal nonequilibrium, in contrast, departures from
the Maxwell distribution are unconstrained, and will in general vary from one
box of gas to another. Similar reasoning holds in any deterministic
hidden-variables theory, where an equilibrium distribution $\rho_{\mathrm{QT}%
}(\lambda)$ yields agreement with quantum-theoretical predictions, whereas
nonequilibrium distributions $\rho(\lambda)\neq\rho_{\mathrm{QT}}(\lambda)$
are unconstrained, and may vary from one experiment to another and from one
time or place to another.

Thus, in the Bell model, for general nonequilibrium ensembles, we should not
expect the distribution $\rho(\boldsymbol{\uplambda})$ to be a fixed law,
instead it must be constrained by experiment. This amounts to putting
experimental limits on the parameters $a_{3}$, $a_{5}$, $...$. We must also
bear in mind that, in principle, the best-fit values could turn out to depend
on the experiment and on the data set. This may seem like an unfortunate
complication. However, it might explain some of the reported inconsistencies
between different experiments involving flavour mixing.

On the other hand, there are circumstances where we may expect to find
essentially the \textit{same} hidden-variables distribution across different
experiments. If an ensemble is already in quantum equilibrium---as might occur
in pilot-wave theory due to past quantum relaxation---a specific novel
physical mechanism could then drive the ensemble away from equilibrium (see
Section 5). If the mechanism is unaffected by the experimental setup, or by
the time and place, it seems plausible that the resulting nonequilibrium
distribution will be essentially the same for all experiments. Thus, while
nonequilibrium corrections may turn out to be contingent, this need not
necessarily be the case.

\section{Neutrino oscillations}

In the standard model, neutrinos are created by vertex reactions induced by
the interaction Lagrangian density \cite{Paschos07,Buras20}%
\begin{equation}
\mathcal{L}_{I}=\frac{g_{w}}{\sqrt{2}}\sum_{l=e,\mu,\tau}\left(  \bar{\nu
}_{Ll}\gamma_{\mu}W^{\mu}l_{L}+\bar{l}_{L}\gamma_{\mu}W^{\dag\mu}\nu
_{Ll}\right)  \,,
\end{equation}
where $g_{w}$ is the weak coupling constant, $\nu_{Ll}$ and $l_{L}$ are
respectively left-handed neutrino and left-handed charged lepton fields,
$\gamma_{\mu}$ are gamma matrices, and $W^{\mu}$ is the $W$-boson field.

The neutrino flavour eigenstates $\left\vert \nu_{e}\right\rangle $,
$\left\vert \nu_{\mu}\right\rangle $, $\left\vert \nu_{\tau}\right\rangle $
are superpositions of mass eigenstates $\left\vert \nu_{1}\right\rangle $,
$\left\vert \nu_{2}\right\rangle $, $\left\vert \nu_{3}\right\rangle $ (with
eigenvalues $m_{1}$, $m_{2}$, $m_{3}$), where the bases are related by the
unitary PMNS mixing matrix. As a result, a beam of neutrinos with energy
$E_{\nu}$ can oscillate between flavour eigenstates over characteristic
distances or wavelengths%
\begin{equation}
\lambda_{ji}\sim\frac{\hslash}{c^{3}}\frac{E_{\nu}}{\Delta m_{ji}^{2}}%
\sim\frac{\mathrm{eV}^{2}}{\Delta m_{ji}^{2}}\frac{E_{\nu}}{\mathrm{GeV}%
}\mathrm{km}\,,
\end{equation}
where $\Delta m_{ji}^{2}=m_{j}^{2}-m_{i}^{2}$ \cite{Akh00,GK07}. With three
mass states, there are two independent frequencies, with (normally ordered)
mass splittings $\Delta m_{31}^{2}\simeq2.5\times10^{-3}\,\mathrm{eV}^{2}$ and
$\Delta m_{21}^{2}\simeq7.4\times10^{-5}\,\mathrm{eV}^{2}$, for atmospheric
and solar oscillations respectively \cite{JUNO26b}. For a reference energy
$E_{\nu}\sim1\,\mathrm{MeV}$, these correspond to wavelengths $\lambda
_{31}\sim400\mathrm{\,m}$ and $\lambda_{21}\sim14\,\mathrm{km}$.

Neutrino oscillations were definitively observed in 1998 by the
Super-Kamiokande Collaboration for atmospheric neutrinos travelling over
distances $L\sim10^{3}\,\mathrm{km}$ and at energies $E_{\nu}\sim
1\,\mathrm{GeV}$, with a typical ratio $L/E_{\nu}\sim10^{3}\,\mathrm{m}%
/\mathrm{MeV}$ \cite{SKC 1998}. The phenomenon has since been confirmed over a
wide range of experiments. However, there are long-standing anomalies and
inconsistencies \cite{Criv24,BSC26}. In particular, some experiments seem to
indicate a flavour change over distances much smaller than the two oscillation
wavelengths established from experiments conducted over larger distances (for
atmospheric and solar neutrinos as well as for long-baseline accelerator
neutrinos). The anomalies take the form of an excess or deficit---known
respectively as appearance or disappearance anomalies---for either $\nu_{e}$
or $\bar{\nu}_{e}$ events.

A notable example is the observed excess of $\nu_{e}$ ($\bar{\nu}_{e}$) events
at relatively short distances from a $\nu_{\mu}$ ($\bar{\nu}_{\mu}$) source,
widely interpreted as evidence for short-baseline $\nu_{\mu}\rightarrow\nu
_{e}$ ($\bar{\nu}_{\mu}\rightarrow\bar{\nu}_{e}$) oscillations, with a ratio
$L/E_{\nu}\sim1\,\mathrm{m}/\mathrm{MeV}$. These appearance anomalies were
first observed by the Liquid Scintillator Neutrino Detector (LSND) for
$\bar{\nu}_{\mu}\rightarrow\bar{\nu}_{e}$ \cite{LSND96,LSND01} ($L\sim
30\,\mathrm{m}$, $E_{\nu}\sim50\,\mathrm{MeV}$) and subsequently confirmed by
the MiniBooNE Collaboration for $\nu_{\mu}\rightarrow\nu_{e}$ \cite{MiniB09}
and $\bar{\nu}_{\mu}\rightarrow\bar{\nu}_{e}$ \cite{MiniB10} ($L\sim
500\,\mathrm{m}$, $E_{\nu}\sim500\,\mathrm{MeV}$). A later improved experiment
at MiniBooNE reported a total $\nu_{e}$ plus $\bar{\nu}_{e}$ excess with a
significance of $4.7\sigma$, rising to $6.0\sigma$ when combined with the LSND
results \cite{MiniB 2018}. However, subsequent observations by the MicroBooNE
Collaboration \cite{MicroB22}, with the same source and a detector at a
comparable distance, found no evidence for an $\nu_{e}$ excess, in apparent
contradiction with the earlier MiniBooNE results. Attempts to explain the
reported short-wavelength oscillations with models including a fourth (light
sterile) neutrino, with a relatively large mass splitting $\Delta m_{41}^{2}$,
now appear to be excluded at $95\%$ confidence by more recent data from the
MicroBooNE Collaboration \cite{MicroB25}. Furthermore, the KATRIN
Collaboration has searched for a characteristic distortion of the energy
spectrum from tritium $\beta$-decay, excluding a large portion of the
sterile-neutrino parameter space \cite{KATRIN25}. Even so, the anomalies
observed by LSND and MiniBooNE remain unexplained.

There are other noteworthy short-baseline anomalies. The long-standing gallium
anomaly concerns a deficit of about $20\%$ in $\nu_{e}$ capture by a gallium
target, from radioactive sources at energies $E_{\nu}\sim1\,\mathrm{MeV}$ and
very short baselines $L\sim1\,\mathrm{m}$ \cite{GA24}. First reported in the
1990s \cite{GA98,GA99}, this disappearance anomaly persists in later
experiments \cite{BEST22} with a significance of at least $4\sigma$
\cite{Giunti22a,GA24}. No widely accepted systematic experimental errors have
been identified. It has recently been suggested that the anomaly may be an
artifact of standard but inaccurate theoretical modelling of the neutrino
capture cross section \cite{GAsoln26}. However, calibration with solar
neutrino data suggests that the usual theoretical capture cross section is
accurate \cite{GAnosoln26}. The less significant reactor antineutrino anomaly
($\sim2.5\sigma$) concerns a deficit of about $6\%$ in $\bar{\nu}_{e}$ events
from nuclear reactors at baselines $L\sim10-100\,\mathrm{m}$ with $E_{\nu}%
\sim4\,\mathrm{MeV}$ \cite{Mention11,RAArev24}. The claimed resolution of this
anomaly by means of revised calculations of reactor fluxes \cite{Giunti22b}
has recently been reevaluated with further calculations and the anomaly
revived ($\sim2.2\sigma$) \cite{Giunti26}.

The reported anomalies have motivated many workers to propose extensions of
the standard model. These include models with Lorentz violation
\cite{KM04a,KM04b,DK12}, sterile \cite{HKZ24} or heavy \cite{G09} neutrino
decay, dark-sector particles \cite{D22}, a new light Higgs boson \cite{A18},
nonstandard matter interactions \cite{LM16}, and neutrinos in large extra
dimensions \cite{Carena17}, as well as $3+N$ oscillation models with three
active and $N$ sterile neutrinos \cite{KMS11,GL11,Conrad13}. However, a
comprehensive explanatory theory remains elusive. In particular, it appears to
be difficult to account for both appearance and disappearance anomalies in a
single coherent framework.

It is not yet known if the anomalies are caused by genuinely new physics, or
if they have a more mundane explanation. If the anomalies are an indication of
new physics, we may reasonably ask if that new physics might include a
violation of the Born rule. We now explore the latter possibility, by applying
the results of Section 2 to neutrino oscillations.

\subsection{Two-flavour approximation}

At a given energy scale, with three neutrino flavours, the atmospheric term in
$\Delta m_{31}^{2}$ dominates at smaller distances, while the solar term in
$\Delta m_{21}^{2}$ dominates at larger distances \cite{Akh00,Lass05}. In both
regimes, we obtain an effective two-flavour approximation, which then allows
us to apply the two-state Bell model.

In a two-state approximation, flavour eigenstates $\left\vert \nu
_{a}\right\rangle $, $\left\vert \nu_{b}\right\rangle $ are superpositions%
\begin{align}
\left\vert \nu_{a}\right\rangle  &  =\left\vert \nu_{1}\right\rangle
\cos\theta_{m}+\left\vert \nu_{2}\right\rangle \sin\theta_{m}\ ,\\
\left\vert \nu_{b}\right\rangle  &  =-\left\vert \nu_{1}\right\rangle
\sin\theta_{m}+\left\vert \nu_{2}\right\rangle \cos\theta_{m}%
\end{align}
of mass eigenstates $\left\vert \nu_{1}\right\rangle $, $\left\vert \nu
_{2}\right\rangle $ (with eigenvalues $m_{1}$, $m_{2}$),\footnote{With a
slight abuse of notation, $m_{1}$, $m_{2}$ would really be $m_{1}$, $m_{3}$ if
the atmospheric term were dominant.} where $\theta_{m}$ is the appropriate
mixing angle in the unitary matrix%
\begin{equation}
R=%
\begin{pmatrix}
\cos\theta_{m} & \sin\theta_{m}\\
-\sin\theta_{m} & \cos\theta_{m}%
\end{pmatrix}
\,.
\end{equation}
For a beam of neutrinos with energy $E_{\nu}>>m_{1}$, $m_{2}$, the states
$\left\vert \nu_{1}\right\rangle $ and $\left\vert \nu_{2}\right\rangle $
propagate in free space with respective relative phases $e^{i\omega t/2}$ and
$e^{-i\omega t/2}$, where the (angular) frequency%
\begin{equation}
\omega=\frac{\Delta m^{2}}{2E_{\nu}} \label{omega}%
\end{equation}
depends on the squared-mass difference $\Delta m^{2}=m_{2}^{2}-m_{1}^{2}$
(employing units $\hbar=c=1$, otherwise we have $\hbar\omega=(m_{2}^{2}%
-m_{1}^{2})c^{4}/2E_{\nu}$). With two mass states, there is only one
oscillation frequency $\omega$, and one characteristic wavelength $\lambda\sim
E_{\nu}/\Delta m^{2}\sim1/\omega$.

We may write%
\begin{equation}
\frac{1}{2}\omega t=\frac{1}{4}\Delta m^{2}\frac{L}{E_{\nu}}\,,
\label{omegat/2}%
\end{equation}
where $L\simeq t$ is the path length. In practice, restoring dimensions, it is
convenient to write%
\begin{equation}
\frac{1}{2}\omega t=\frac{1}{4}\frac{c^{3}}{\hbar}\Delta m^{2}\frac{L}{E_{\nu
}}\approx1.27\times\frac{\Delta m^{2}}{\mathrm{eV}^{2}}\frac{L}{\mathrm{km}%
}\frac{\mathrm{GeV}}{E_{\nu}}\,,
\end{equation}
where $L\simeq ct$ and the factor $1.27$ is dimensionless.

The oscillating two-state neutrino system may be represented in Bloch space,
with $\left\vert \nu_{1}\right\rangle $ and $\left\vert \nu_{2}\right\rangle $
corresponding to unit vectors pointing up and down the $z$-axis respectively.
The system has an effective Hamiltonian%
\begin{equation}
\hat{H}=-\frac{1}{2}\omega\hat{\sigma}_{z}%
\end{equation}
(in the mass basis), where $\hat{\sigma}_{z}$ is the Pauli $z$-spin operator.
For an arbitrary density operator%
\[
\hat{\rho}=\frac{1}{2}(\hat{I}+\mathbf{P}_{\mathrm{QT}}\cdot\boldsymbol{\hat
{\upsigma}})\,,
\]
the mean polarisation $\mathbf{P}_{\mathrm{QT}}=\mathrm{Tr}(\hat{\rho
}\boldsymbol{\hat{\upsigma}})$ evolves as%
\begin{equation}
\frac{d\mathbf{P}_{\mathrm{QT}}}{dt}=\mathbf{k}\times\mathbf{P}_{\mathrm{QT}}%
\end{equation}
where $\mathbf{k}=(0,0,-\omega)$. This implies a rigid rotation of the vector
$\mathbf{P}_{\mathrm{QT}}$ around the $\mathbf{k}$-axis with angular speed
$\omega$.

An initial pure flavour state%
\begin{equation}
\hat{\rho}(0)=\left\vert \nu_{a}\right\rangle \left\langle \nu_{a}\right\vert
\,,
\end{equation}
with%
\begin{equation}
\mathbf{P}_{\mathrm{QT}}(0)=(\sin2\theta_{m},0,\cos2\theta_{m})\,, \label{P0}%
\end{equation}
then evolves into a pure state with%
\begin{equation}
\mathbf{P}_{\mathrm{QT}}(t)=(\sin2\theta_{m}\cos\omega t,-\sin2\theta_{m}%
\sin\omega t,\cos2\theta_{m}) \label{P1}%
\end{equation}
(where $\left\vert \mathbf{P}_{\mathrm{QT}}(t)\right\vert =1$). The quantum
survival probability (for $\nu_{a}\rightarrow\nu_{a}$)%
\begin{equation}
p_{\mathrm{QT}}^{a\rightarrow a}(t)=\mathrm{Tr}(\hat{\rho}(t)\left\vert
\nu_{a}\right\rangle \left\langle \nu_{a}\right\vert )
\end{equation}
is found to be%
\begin{equation}
p_{\mathrm{QT}}^{a\rightarrow a}(t)=1-\frac{1}{2}\sin^{2}(2\theta_{m}%
)(1-\cos\omega t) \label{pQT_sur}%
\end{equation}
or%
\begin{equation}
p_{\mathrm{QT}}^{a\rightarrow a}(t)=1-\sin^{2}(2\theta_{m})\sin^{2}(\omega
t/2)\,. \label{pQT_sur2}%
\end{equation}

Thus the quantum oscillation probability (for $\nu_{a}\rightarrow\nu_{b}$)%
\begin{equation}
p_{\mathrm{QT}}^{a\rightarrow b}(t)=1-p_{\mathrm{QT}}^{a\rightarrow a}(t)
\end{equation}
takes the form%
\begin{equation}
p_{\mathrm{QT}}^{a\rightarrow b}(t)=\sin^{2}(2\theta_{m})\sin^{2}(\omega t/2)
\label{pQTatob}%
\end{equation}
or, in terms of path length $L$,%
\begin{equation}
p_{\mathrm{QT}}^{a\rightarrow b}(L)=\sin^{2}(2\theta_{m})\sin^{2}\left(
\frac{1}{4}\Delta m^{2}\frac{L}{E_{\nu}}\right)  \,, \label{pQTatob2}%
\end{equation}
where $p_{\mathrm{QT}}^{a\rightarrow b}(L)$ ranges from $0$ to $\sin
^{2}(2\theta_{m})$. We may then define an oscillation length,%
\begin{equation}
L_{\mathrm{osc}}=\frac{4\pi E_{\nu}}{\Delta m^{2}}\simeq2.48\frac
{\mathrm{eV}^{2}}{\Delta m^{2}}\frac{E_{\nu}}{\mathrm{GeV}}\mathrm{km}\ ,
\label{L_osc}%
\end{equation}
equal to the distance between neighbouring minima or maxima of (\ref{pQTatob2}).

The sinusoidal dependence of the oscillation probability (\ref{pQTatob2}), as
a function of $L/E_{\nu}$, was approximately confirmed by the Super-Kamiokande
Collaboration for atmospheric neutrinos \cite{SKC 2004,Kajita 2010}. The
KamLAND Collaboration also confirmed the expected distortion of the energy
spectrum, induced by oscillation effects, for neutrinos from nuclear reactors
\cite{KLC 2005}. Since then, oscillation data have accumulated from numerous
experiments, providing a rich testing ground for further study.

\subsection{Born violations}

We may write the quantum survival probability (\ref{pQT_sur}) as%
\begin{equation}
p_{\mathrm{QT}}^{a\rightarrow a}(t)=\frac{1}{2}(1+\mathbf{P}_{\mathrm{QT}%
}(0)\cdot\mathbf{P}_{\mathrm{QT}}(t))=\frac{1}{2}(1+\cos\theta(t))\ ,
\label{Malus_neutrino}%
\end{equation}
where%
\begin{equation}
\cos\theta(t)=\mathbf{P}_{\mathrm{QT}}(0)\cdot\mathbf{P}_{\mathrm{QT}%
}(t)=1-\sin^{2}(2\theta_{m})(1-\cos\omega t) \label{cos_theta}%
\end{equation}
or%
\begin{equation}
\cos\theta(t)=1-2\sin^{2}(2\theta_{m})\sin^{2}(\omega t/2)\,,
\label{cos_theta2}%
\end{equation}
where $\cos\theta(t)$ ranges from $1-2\sin^{2}(2\theta_{m})$ to $1$.

The expression (\ref{Malus_neutrino}) coincides with the general probability
law (\ref{Malus_general}) for a two-state system if we replace%
\begin{equation}
\mathbf{m}\rightarrow\mathbf{P}_{\mathrm{QT}}(0)\,,\,\,\,\mathbf{P}%
_{\mathrm{QT}}\rightarrow\mathbf{P}_{\mathrm{QT}}(t)\,.
\end{equation}
Thus, $p_{\mathrm{QT}}^{a\rightarrow a}(t)$ is equal to the probability
$p_{\mathrm{QT}}^{+}(\mathbf{m})$ of obtaining the outcome $\sigma=+1$, for a
quantum measurement of the observable $\hat{\sigma}=\mathbf{m}\cdot
\boldsymbol{\hat{\upsigma}}$ associated with an axis $\mathbf{m}=\mathbf{P}%
_{\mathrm{QT}}(0)$ in Bloch space (corresponding to measuring for the presence
of a neutrino with flavour state $\left\vert \nu_{a}\right\rangle $), where
the measurement is performed at time $t$ on a system with time-dependent mean
polarisation $\mathbf{P}_{\mathrm{QT}}(t)$ \cite{AV07}. The angle $\theta(t)$
between $\mathbf{m}$ and $\mathbf{P}_{\mathrm{QT}}(t)$ is of course time-dependent.

As noted for a general two-state system, the quantum probability
(\ref{Malus_neutrino}) is equivalent to additive expectation values for
noncommuting observables---a peculiarity of the quantum formalism which breaks
down for nonequilibrium ensembles \cite{AV04}. A neutrino beam with an
anomalous distribution $\rho(\boldsymbol{\uplambda})\neq\rho_{\mathrm{QT}%
}(\boldsymbol{\uplambda})$ of hidden variables will display nonlinear
expectation values (\ref{Enonlin}), as well as anomalous survival and
oscillation probabilities \cite{AV07}.

It will be convenient to write (\ref{cos_theta}) as%
\begin{equation}
\cos\theta(t)=p+q\cos\omega t\,, \label{costh(t)}%
\end{equation}
with%
\begin{equation}
p=\cos^{2}(2\theta_{m})\,,\,\,q=\sin^{2}(2\theta_{m})
\end{equation}
($p+q=1$), so that (\ref{Malus_neutrino}) takes the form%
\begin{equation}
p_{\mathrm{QT}}^{a\rightarrow a}(t)=1-\frac{1}{2}q+\frac{1}{2}q\cos\omega t\,.
\label{pQT_sur3}%
\end{equation}

Applying the general formalism developed in Section 2, we may now consider
nonequilibrium survival probabilities,%
\begin{equation}
p^{a\rightarrow a}(t)=p_{\mathrm{QT}}^{a\rightarrow a}(t)+\Delta
p^{a\rightarrow a}(t)\,,
\end{equation}
with Born-rule violating terms $\Delta p^{a\rightarrow a}$ whose frequency
content are of particular interest.

\subsubsection{One-parameter corrections}

For the one-parameter nonequilibrium model (\ref{model_a3}), we have a
survival probability%
\begin{equation}
p^{a\rightarrow a}(t)=\frac{1}{2}+\left(  \frac{1}{2}-a_{3}\right)  \cos
\theta(t)+a_{3}\cos^{3}\theta(t)\,,
\end{equation}
where $a_{3}$ is a (presumably small) parameter to be determined by
experiment. Making use of (\ref{costh(t)}), with%
\begin{equation}
\cos^{2}\omega t=\frac{1}{2}\left(  1+\cos2\omega t\right)  \ ,\ \cos
^{3}\omega t=\frac{3}{4}\cos\omega t+\frac{1}{4}\cos3\omega t\ ,
\label{cospow1}%
\end{equation}
we find%
\begin{equation}
p^{a\rightarrow a}(t)=c_{0}+c_{1}\cos\omega t+c_{2}\cos2\omega t+c_{3}%
\cos3\omega t\,, \label{1-param_surv}%
\end{equation}
where%
\begin{align}
c_{1}  &  =\frac{1}{2}q+a_{3}\left(  2q-6q^{2}+\frac{15}{4}q^{3}\right)  \ ,\\
c_{2}  &  =\frac{3}{2}a_{3}(1-q)q^{2}\ ,\ \ c_{3}=\frac{1}{4}a_{3}q^{3}\ ,
\end{align}
with%
\begin{equation}
c_{0}=1-c_{1}-c_{2}-c_{3}%
\end{equation}
(as required by $p^{a\rightarrow a}(0)=1$). In addition to the usual quantum
frequency $\omega$, we have two anomalous frequencies $2\omega$ and $3\omega$.

Noting that%
\begin{equation}
\cos n\omega t=1-2\sin^{2}(n\omega t/2) \label{cosn}%
\end{equation}
(for any $n$), the corrected oscillation probability $p^{a\rightarrow
b}(t)=1-p^{a\rightarrow a}(t)$ takes the form%
\begin{equation}
p^{a\rightarrow b}(t)=2c_{1}\sin^{2}(\omega t/2)+2c_{2}\sin^{2}2(\omega
t/2)+2c_{3}\sin^{2}3(\omega t/2)\ , \label{1-param_osc}%
\end{equation}
where $q=\sin^{2}(2\theta_{m})$ and $\omega t/2=\Delta m^{2}(L/4E_{\nu})$.
This is to be compared with the quantum-theoretical result (\ref{pQTatob}) or
$p_{\mathrm{QT}}^{a\rightarrow b}(t)=q\sin^{2}(\omega t/2)$.

We have a nonequilibrium oscillation model with a total of three parameters,
$\theta_{m}$, $\Delta m^{2}$, and $a_{3}$, to be fitted to a given dataset.
The uncorrected quantum model has only two parameters, $\theta_{m}$ and
$\Delta m^{2}$.

Recall that, in nonequilibrium, events with equilibrium probabilities $0$ or
$1$ remain events with respective nonequilibrium probabilities $0$ or $1$,
hence indeed $p^{a\rightarrow b}(0)=0$ and $p^{a\rightarrow a}(0)=1$.

\subsubsection{Two-parameter corrections}

For the two-parameter nonequilibrium model (\ref{model_a5}), we have a
survival probability%
\begin{equation}
p^{a\rightarrow a}(t)=\frac{1}{2}+\left(  \frac{1}{2}-a_{3}-a_{5}\right)
\cos\theta(t)+a_{3}\cos^{3}\theta(t)+a_{5}\cos^{5}\theta(t)\,.
\end{equation}
Again using (\ref{costh(t)}), and%
\begin{equation}
\cos^{4}(\omega t)=\frac{3}{8}+\frac{1}{2}\cos2\omega t+\frac{1}{8}\cos4\omega
t\ ,\ \cos^{5}(\omega t)=\frac{5}{8}\cos\omega t+\frac{5}{16}\cos3\omega
t+\frac{1}{16}\cos5\omega t \label{cospow2}%
\end{equation}
(as well as (\ref{cospow1})), we find%
\begin{equation}
p^{a\rightarrow a}(t)=c_{0}+c_{1}\cos(\omega t)+c_{2}\cos(2\omega t)+c_{3}%
\cos(3\omega t)+c_{4}\cos(4\omega t)+\ c_{5}\cos(5\omega t)\ ,
\label{2-param_surv}%
\end{equation}
where now%
\begin{align}
&  c_{1}=\frac{1}{2}q+a_{3}\left(  2q-6q^{2}+\frac{15}{4}q^{3}\right)
+a_{5}\left(  4q-20q^{2}+\frac{75}{2}q^{3}-35q^{4}+\frac{105}{8}q^{5}\right)
\ ,\\
&  c_{2}=\frac{3}{2}a_{3}(1-q)q^{2}+5a_{5}\left(  q^{2}-3q^{3}+\frac{7}%
{2}q^{4}-\frac{3}{2}q^{5}\allowbreak\right)  \ ,\\
&  c_{3}=\frac{1}{4}a_{3}q^{3}+\frac{5}{2}a_{5}\left(  q^{3}-2q^{4}+\frac
{9}{8}q^{5}\right)  \ ,\\
&  c_{4}=\frac{5}{8}a_{5}(1-q)q^{4}\allowbreak\ ,\ c_{5}=\frac{1}{16}%
a_{5}q^{5}\ ,
\end{align}
with%
\begin{equation}
c_{0}=1-c_{1}-c_{2}-c_{3}-c_{4}-c_{5}%
\end{equation}
(again as required by $p^{a\rightarrow a}(0)=1$).

Again using (\ref{cosn}), the corrected oscillation probability takes the form%
\begin{equation}
p^{a\rightarrow b}(t)=2c_{1}\sin^{2}(\omega t/2)+2c_{2}\sin^{2}2(\omega
t/2)+2c_{3}\sin^{2}3(\omega t/2)+2c_{4}\allowbreak\sin^{2}4(\omega
t/2)+2c_{5}\sin^{2}5(\omega t/2) \label{2-param_osc}%
\end{equation}
(reducing of course to the one-parameter case when $a_{5}=0$).

We now have a nonequilibrium model with a total of four parameters,
$\theta_{m}$, $\Delta m^{2}$, $a_{3}$, and $a_{5}$, to be fitted to a given
dataset, and four anomalous frequencies $2\omega$, $3\omega$, $4\omega$, and
$5\omega$.

\subsubsection{General anomalous frequencies}

Our general probability $p^{+}(x)$ takes the form (\ref{power2}), with the
constraint (\ref{constr}). Writing%
\begin{equation}
p^{+}(x)=p_{\mathrm{QT}}^{+}(x)+\Delta p^{+}(x)\,,
\end{equation}
the general correction $\Delta p^{+}(x)$ reads%
\begin{equation}
\Delta p^{+}(x)=\left(  a_{1}-\frac{1}{2}\right)  x+a_{3}x^{3}+a_{5}%
x^{5}+...\,.
\end{equation}
It may be useful to know which neutrino oscillation frequencies are implied by
such corrections.

The quantum survival probability (\ref{Malus_neutrino}) receives the
general\textit{ }correction%
\begin{equation}
\Delta p^{a\rightarrow a}(t)=\left(  a_{1}-\frac{1}{2}\right)  \cos
\theta(t)+a_{3}\cos^{3}\theta(t)+a_{5}\cos^{5}\theta(t)+...\,,
\end{equation}
with the constraint (\ref{constr}), where $\cos\theta(t)$ is given by
(\ref{costh(t)}). We may write%
\begin{equation}
\Delta p^{a\rightarrow a}(t)=\Delta p_{1}^{a\rightarrow a}(t)+\Delta
p_{3}^{a\rightarrow a}(t)+\Delta p_{5}^{a\rightarrow a}(t)+...+\Delta
p_{n}^{a\rightarrow a}(t)+...
\end{equation}
(with $n$ odd only), where the subscript $n$ denotes a term proportional to
$\cos^{n}\theta(t)$. Schematically, the first term%
\begin{equation}
\Delta p_{1}^{a\rightarrow a}(t)=\left(  a_{1}-\frac{1}{2}\right)  \cos
\theta(t)\sim1+\cos\omega t
\end{equation}
contains only the quantum frequency $\omega$. For $n\geq3$ ($n$ odd only), we
have%
\begin{equation}
\Delta p_{n}^{a\rightarrow a}(t)=a_{n}(p+q\cos\omega t)^{n}\,,
\end{equation}
or%
\begin{equation}
\Delta p_{n}^{a\rightarrow a}(t)\sim1+\cos\omega t+\cos^{2}\omega
t+...+\cos^{n}\omega t
\end{equation}
(including all integer powers from $0$ to $n$).

To see the frequency content, note that, again schematically,%
\begin{align}
\cos^{n}\omega t  &  \sim\cos\omega t+\cos3\omega t+\cos5\omega t+...+\cos
n\omega t\,\,\,\,(n\,\,\mathrm{odd})\,,\\
\cos^{n}\omega t  &  \sim1+\cos2\omega t+\cos4\omega t+\cos6\omega t+...+\cos
n\omega t\,\,\,\,(n\,\,\mathrm{even})\,,
\end{align}
and so we obtain, finally,%
\begin{equation}
\Delta p_{n}^{a\rightarrow a}(t)\sim1+\cos\omega t+\cos2\omega t+\cos3\omega
t+\cos4\omega t+...+\cos n\omega t\,.
\end{equation}
The correction $\Delta p_{n}^{a\rightarrow a}$ contains frequencies including
all (even and odd) integer multiples of $\omega$, from $0$ up to $n\omega$.
Since $n$ is an arbitrarily large odd integer, the corrections can include all
integer multiples of $\omega$. Thus, we obtain an infinite set of possible
anomalous frequencies%
\begin{equation}
\omega_{n}=n\omega\ \ \ (n=2,3,4,...)\ , \label{omega_anom}%
\end{equation}
where now $n$ denotes any integer larger than $1$.

Similarly, the quantum oscillation probability (\ref{pQTatob}) receives a
general correction $\Delta p^{a\rightarrow b}(t)=-\Delta p^{a\rightarrow
a}(t)$, which again potentially includes all the anomalous frequencies
(\ref{omega_anom}).

Because each correction term is a function of $\omega t\propto L/E_{\nu}$, the
oscillation probability remains a function of the ratio $L/E_{\nu}$,%
\begin{equation}
p^{a\rightarrow b}=p^{a\rightarrow b}(L/E_{\nu})\,.
\end{equation}
Thus the oscillatory dependence can be probed by varying either $L$ or
$E_{\nu}$ (or both), just as for the uncorrected quantum probability
$p_{\mathrm{QT}}^{a\rightarrow b}$.

\subsubsection{Contrast with sterile neutrinos}

It may be useful to point out some key observational differences between our
model of neutrino oscillations with Born violations and models with additional
(sterile)\ neutrino flavours.

For a two-state system with flavours $\nu_{a}$ and $\nu_{b}$, if we begin with
an initial pure $\nu_{a}$ beam, then in the presence of Born violations we
necessarily have%
\begin{equation}
p^{a\rightarrow a}(t)+p^{a\rightarrow b}(t)=1\ .
\end{equation}
If instead we confine ourselves to the Born rule, but add a sterile neutrino
$\nu_{s}$, we necessarily have%
\begin{equation}
p_{\mathrm{QT}}^{a\rightarrow a}(t)+p_{\mathrm{QT}}^{a\rightarrow
b}(t)=1-p_{\mathrm{QT}}^{a\rightarrow s}(t)<1\ .
\end{equation}
Similarly, for a three-state system with $\nu_{e}$, $\nu_{\mu}$, and
$\nu_{\tau}$, with (for example) an initial pure $\nu_{e}$ beam, we have%
\begin{equation}
p^{e\rightarrow e}(t)+p^{e\rightarrow\mu}(t)+p^{e\rightarrow\tau}(t)=1
\end{equation}
for any nonequilibrium distribution. In contrast, with an additional sterile
neutrino $\nu_{s}$, the Born-rule probabilities will satisfy%
\begin{equation}
p_{\mathrm{QT}}^{e\rightarrow e}(t)+p_{\mathrm{QT}}^{e\rightarrow\mu
}(t)+p_{\mathrm{QT}}^{e\rightarrow\tau}(t)=1-p_{\mathrm{QT}}^{e\rightarrow
s}(t)<1\ .
\end{equation}
Clearly, there is a fundamental inequivalence between the two types of models:
one cannot mimic the other. A nonequilibrium model changes the oscillation
probabilities without introducing any new mass or flavour states, hence the
probabilities are confined to the usual possible outcomes. In contrast, models
with a sterile neutrino release probability to the additional state $\nu_{s}$.

Another key difference concerns the frequency content. In a
quantum-theoretical model with a single sterile neutrino, we have one
anomalous frequency, whereas in a nonequilibrium model we have (potentially) a
countable infinity of anomalous frequencies. Furthermore, to mimic one of the
nonequilibrium integer-multiple frequencies (\ref{omega_anom}), a sterile
neutrino model would require a finely tuned mass splitting. For example, with
a quantum frequency $\omega_{21}\sim\Delta m_{21}^{2}/E_{\nu}$ induced by a
mass splitting $\Delta m_{21}^{2}$, introducing a sterile neutrino of mass
$m_{s}$ will induce a new oscillation frequency $\omega_{s1}\sim\Delta
m_{s1}^{2}/E_{\nu}$. To obtain a ratio $\omega_{s1}/\omega_{21}$ coinciding
with an exact integer $n\geq2$, we require $\Delta m_{s1}^{2}=n\Delta
m_{21}^{2}$ or%
\begin{equation}
m_{s}^{2}=m_{1}^{2}+n(m_{2}^{2}-m_{1}^{2})\ .
\end{equation}
While possible in principle, such a relation would appear contrived, unless
there were some deeper theoretical reason for it.

\subsection{Data analysis and contingent corrections}

A fit to the oscillation model (\ref{1-param_surv}), with one nonequilibrium
parameter $a_{3}$, has been performed with short-baseline data from the Daya
Bay reactor neutrino experiment \cite{DB 2023}, in which the disappearance of
electron antineutrinos is interpreted as evidence for flavour oscillations.
The main results are the limits \cite{VV3}%
\begin{equation}
-0.175<a_{3}<0.006 \label{68pc}%
\end{equation}
at 68\% confidence, and the lower bound%
\begin{equation}
a_{3}>-0.204 \label{95pc}%
\end{equation}
at 95\% confidence. The best-fit value,%
\begin{equation}
a_{3}=-0.118\ , \label{best}%
\end{equation}
may seem of surprisingly large magnitude. However, as a function of
$x=\cos\theta$, the best-fit cubic probability (\ref{model_a3_x}) remains
close to the Born-rule linear probability (\ref{model_QT}), while being
slightly preferred. Our model (\ref{1-param_surv}) also includes anomalous
frequencies $2\omega$ and $3\omega$, which may be searched for by applying
well-known methods to extract small periodic signals from noisy data
\cite{VV3}. More extensive fits and tests will be carried out in future work.
One might also consider the two-parameter model (\ref{2-param_surv}), which
includes anomalous frequencies $4\omega$ and $5\omega$.

It may be of particular interest to conduct a general search for the anomalous
frequencies (\ref{omega_anom}) permitted by a nonequilibrium Bell model. For a
given mass splitting $\Delta m^{2}$, quantum theory predicts oscillations over
a characteristic wavelength $\lambda\sim E_{\nu}/\Delta m^{2}\sim1/\omega$. A
nonequilibrium correction of frequency $n\omega$ yields oscillations over an
additional and shorter wavelength%
\begin{equation}
\lambda_{m}\sim1/n\omega\ . \label{lambda_m}%
\end{equation}
This might be compared with the short-baseline anomalies observed in some
experiments, with a ratio $L/E_{\nu}\sim1\,\mathrm{m}/\mathrm{MeV}$. As we
have noted, for a reference energy $E_{\nu}\sim1\,\mathrm{MeV}$, atmospheric
and solar oscillations occur at respective wavelengths $\lambda_{31}%
\sim400\mathrm{\,m}$ and $\lambda_{21}\sim14\,\mathrm{km}$. In contrast, with
the same reference energy, the anomalous oscillations reported by the LSND and
MiniBooNE Collaborations occur at baselines $L\sim1\,\mathrm{m}$
\cite{LSND96,LSND01,MiniB09,MiniB10,MiniB 2018}. The gallium anomaly, at
energies $E_{\nu}\sim1\,\mathrm{MeV}$, also occurs at $L\sim1\,\mathrm{m}$
\cite{GA24}. If we attempt to interpret these anomalies as caused by a shorter
nonequilibrium wavelength (\ref{lambda_m}), then for a two-state atmospheric
model with $\lambda_{31}\sim400\mathrm{\,m}$ we would require an integer
multiple%
\begin{equation}
n_{\mathrm{atmos}}\sim4\times10^{2}\ ,
\end{equation}
whereas for a two-state solar model with $\lambda_{21}\sim14\,\mathrm{km}$ we
would require%
\begin{equation}
n_{\mathrm{solar}}\sim1.4\times10^{4}\ .
\end{equation}

Finally, a more difficult, and potentially more insightful, undertaking would
be to reconsider available datasets in the light of possible contingent
corrections, whereby the observed oscillation probabilities may turn out to be
experiment-dependent. As discussed in Section 2.5, in a nonequilibrium
hidden-variables theory, the underlying distribution $\rho(\lambda)\neq
\rho_{\mathrm{QT}}(\lambda)$ could vary from one experiment to
another---conducted at different times, or places, or with different
equipment---in which case the corrected probabilities will vary from one
experiment to another. In the Bell model, this would take the form of
nonequilibrium parameters $a_{3}$, $a_{5}$, $...$ , and associated anomalous
frequencies, that actually vary across experiments. Such contingent
corrections might be found to play a role in explaining some of the apparent
contradictions between different datasets. As a notable example, the excess of
$\nu_{e}$ ($\bar{\nu}_{e}$) events at short distances first observed by the
LSND Collaboration \cite{LSND96,LSND01} was not observed by the KARMEN
Collaboration \cite{KAR02}, despite testing the same oscillation channel
($\bar{\nu}_{\mu}\rightarrow\bar{\nu}_{e}$ from muon decay at rest), yielding
results in conflict with the LSND experiment. Even so, later experiments by
the MiniBooNE Collaboration \cite{MiniB09,MiniB10,MiniB 2018} did observe an
excess, consistent with the LSND results. Confoundingly, however, an
experiment by the MicroBooNE Collaboration \cite{MicroB22}, using the same
source as MiniBooNE and with a detector at a similar distance, but conducted
years later, did not observe an excess. The cause of these inconsistencies
remains unknown. Whether the inconsistencies are related to a theoretical
contingency as discussed here, or if they have some other explanation, remains
to be seen.

\section{Quark flavour mixing}

We now turn our attention to quark flavour mixing and reported anomalies thereof.

Quarks undergo flavour-changing transitions mediated by weak interactions.
Such flavour mixing is generated by the CKM matrix, whose elements $V_{ij}$
allow transitions from up-type quarks $i=u$, $c$, $t$ to down-type quarks
$j=d$, $s$, $b$. The values $V_{ij}$ are not determined by the standard model
and must be measured experimentally. The standard model does predict, however,
that the CKM matrix is unitary (by construction). This prediction is widely
regarded as a stringent test and a possible probe of new physics.

There have been numerous reports suggesting an experimental breaking of CKM
unitarity \cite{Criv22,Criv23,Criv24,PDG 2024}. A global fit of several best
measurements of $V_{ud}$ and $V_{us}$ indicates a deficit in first-row
unitarity at the $3\sigma$ level, an intriguing tension which may hint at new
physics \cite{CKM PLB 2023}. Other studies report similar tensions of up to
$4\sigma$ \cite{CKM PRL 2020}. There are also reports of inconsistent results
for $\left\vert V_{us}\right\vert $ across different experiments
\cite{Criv23,PDG 2024,Kirk26}.

As with the PMNS matrix elements for neutrino mixing, since the elements
$V_{ij}$ are not determined by any known physics, it seems plausible that the
CKM matrix may somehow provide a portal to new physics beyond the standard
model. The reported anomalies or tensions have motivated many workers to
propose extended models of particle physics, including models with vector-like
(non-chiral) quarks, vector-like leptons, heavy vector bosons, and leptoquarks
\cite{Criv22,Criv23,Criv24,Ciri24}.

Here we consider how the reported anomalies might signal a violation of the
Born rule. To model quark flavour mixing with hidden variables requires, for
example, an appropriate generalisation of the two-state Bell model. For our
purposes, general model-independent reasoning will suffice.

\subsection{CKM matrix and non-unitarity}

In the standard model, the CKM matrix%
\begin{equation}
V=%
\begin{pmatrix}
V_{ud} & V_{us} & V_{ub}\\
V_{cd} & V_{cs} & V_{cb}\\
V_{td} & V_{ts} & V_{tb}%
\end{pmatrix}
\end{equation}
appears in Lagrangian-density interaction terms \cite{Paschos07,Buras20}%
\begin{equation}
\mathcal{L}_{I}=\frac{g_{w}}{\sqrt{2}}\left(  \bar{u}_{Li}V_{ij}\gamma_{\mu
}W^{\mu}d_{Lj}+\bar{d}_{Li}V_{ij}^{\dag}\gamma_{\mu}W^{\dag\mu}u_{Lj}\right)
\,,
\end{equation}
where $u_{Li}$ and $d_{Li}$ are respectively left-handed up-type and
left-handed down-type quark fields. These terms generate flavour-changing
transitions, such as $u\rightarrow d+W^{+}$, whose Feynman amplitude has a
vertex factor%
\begin{equation}
i\frac{g_{w}}{\sqrt{2}}V_{ud}^{\ast}\gamma_{\mu}P_{L}%
\end{equation}
(with $P_{L}=\frac{1}{2}(1-\gamma_{5})$). If an up quark undergoes a weak
decay, we have respective quantum-theoretical probabilities%
\begin{equation}
p_{\mathrm{QT}}^{u\rightarrow d}=\left\vert V_{ud}\right\vert ^{2}%
\,,\,\,\,p_{\mathrm{QT}}^{u\rightarrow s}=\left\vert V_{us}\right\vert
^{2}\,,\,\,\,p_{\mathrm{QT}}^{u\rightarrow b}=\left\vert V_{ub}\right\vert
^{2}%
\end{equation}
for the decay to produce a down quark, a strange quark, or a bottom quark (and
similarly for weak decays of charm and top quarks).

By construction, the CKM matrix is unitary,%
\begin{equation}
V_{ik}(V^{\dag})_{kj}=V_{ik}V_{jk}^{\ast}=\delta_{ij}\,.
\end{equation}
First-row unitarity,%
\begin{equation}
\left\vert V_{ud}\right\vert ^{2}+\left\vert V_{us}\right\vert ^{2}+\left\vert
V_{ub}\right\vert ^{2}=1\,, \label{CKM unit}%
\end{equation}
then implies the expected total probability%
\begin{equation}
p_{\mathrm{QT}}^{u\rightarrow d}+p_{\mathrm{QT}}^{u\rightarrow s}%
+p_{\mathrm{QT}}^{u\rightarrow b}=1\,.
\end{equation}
Because $\left\vert V_{ub}\right\vert ^{2}$ is small, the relation
(\ref{CKM unit}) is often simplified to the Cabibbo unitarity condition%
\begin{equation}
V_{ud}^{2}+V_{us}^{2}=1\,, \label{Cab}%
\end{equation}
with $V_{ud}=\cos\theta_{C}$ and $V_{us}=\sin\theta_{C}$, where $\theta_{C}$
is the Cabibbo angle.

The relations (\ref{CKM unit}) and (\ref{Cab}) have been tested experimentally
and, as noted, anomalies have been reported \cite{Criv22,Criv23,Criv24,PDG
2024}. In particular, there appears to be a deficit in the condition
(\ref{Cab}) (the Cabibbo angle anomaly) at the $3\sigma$ level \cite{CKM PLB
2023}, with some authors reporting discrepancies of up to $4\sigma$ \cite{CKM
PRL 2020}.

\subsection{Born violations}

In the presence of Born-rule violations, the quantum-theoretical probabilities
$p_{\mathrm{QT}}^{i\rightarrow j}=\left\vert V_{ij}\right\vert ^{2}$ for
flavour-changing transitions $i\rightarrow j$ will be corrected:%
\[
p^{i\rightarrow j}=\left\vert V_{ij}\right\vert ^{2}+\Delta p^{i\rightarrow
j}\,.
\]
The corrections $\Delta p^{i\rightarrow j}$ could arise from an appropriate
hidden-variables model---such as pilot-wave theory for non-Abelian gauge
fields \cite{EMP25}, or a generalisation of the two-state Bell model---applied
to nonequilibrium ensembles. It is important to note, however, that in the
absence of new degrees of freedom (such as extra particle states), the
non-Born probabilities will necessarily still sum to 1, for example%
\begin{equation}
p^{u\rightarrow d}+p^{u\rightarrow s}+p^{u\rightarrow b}=1\,.
\end{equation}
It might then seem as if the effective observed values $\left(  \left\vert
V_{ij}\right\vert ^{2}\right)  _{\mathrm{eff}}$ of the squared CKM matrix
elements will still obey the usual unitarity conditions (\ref{CKM unit}) and
(\ref{Cab}), and that any observed non-unitarity cannot be explained by a
nonequilibrium hidden-variables theory.

However, this argument assumes that data concerning different matrix elements
$V_{ij}$ are being drawn from the same experiment, with the same anomalous
distribution of hidden variables, and hence with the same Born-rule
corrections $\Delta p^{i\rightarrow j}$. If, for example, we measure
probabilities $p_{A}^{u\rightarrow d}$, $p_{A}^{u\rightarrow s}$, and
$p_{A}^{u\rightarrow b}$ in a given experiment $A$, then we must indeed find%
\begin{equation}
p_{A}^{u\rightarrow d}+p_{A}^{u\rightarrow s}+p_{A}^{u\rightarrow b}=1\,.
\label{AAA=1}%
\end{equation}
But, as we discussed in Section 2.5, the corrections $\Delta p^{i\rightarrow
j}$ could vary from one experiment to another. If we measure different
probabilities $p_{A}^{u\rightarrow d}$, $p_{B}^{u\rightarrow s}$,
$p_{C}^{u\rightarrow b}$ in different experiments $A$, $B$, $C$ then, on the
contrary, we can find%
\begin{equation}
p_{A}^{u\rightarrow d}+p_{B}^{u\rightarrow s}+p_{C}^{u\rightarrow b}\neq1\,.
\label{ABCnot=1}%
\end{equation}

Thus, in a model with nonequilibrium Born violations, if we combine
flavour-changing transition data from different experiments, we may generate
an \textit{apparent} non-unitarity of the CKM matrix. It therefore seems
possible that such a model might account for reported violations of the
unitarity conditions (\ref{CKM unit}) and (\ref{Cab}), since data from
different experiments are indeed combined when testing these conditions. For
example, the cited $3\sigma$ deficit in the unitarity relation (\ref{Cab}) is
obtained by combining measurements of $V_{ud}$ from superallowed $\beta$
decays with measurements of $V_{us}$ from kaon decays \cite{CKM PLB 2023}.

Furthermore, again in a nonequilibrium model, attempts to measure even just
one matrix element $V_{ij}$ will yield an effective squared value%
\begin{equation}
\left(  \left\vert V_{ij}\right\vert ^{2}\right)  _{\mathrm{eff}}%
=p_{E}^{i\rightarrow j} \label{modV2}%
\end{equation}
that could vary from one experiment $E$ to another experiment $E^{\prime}$.
This would generate an apparent inconsistency between different experiments,
as for example seems to be the case for reported measurements of $\left\vert
V_{us}\right\vert $ \cite{Criv23,PDG 2024,Kirk26}.

\subsection{Consistent and inconsistent datasets}

Our proposed approach to understanding CKM anomalies has three immediate
implications, which might be tested at least in principle.

First, tensions with CKM unitarity could be found to fluctuate across
different sets of experiments. As noted, if we measure $p_{A}^{u\rightarrow
d}$, $p_{B}^{u\rightarrow s}$, $p_{C}^{u\rightarrow b}$ in experiments $A$,
$B$, $C$, their sum (\ref{ABCnot=1}) can depart from $1$. If we then measure
$p_{A^{\prime}}^{u\rightarrow d}$, $p_{B^{\prime}}^{u\rightarrow s}$,
$p_{C^{\prime}}^{u\rightarrow b}$ in a different set of experiments
$A^{\prime}$, $B^{\prime}$, $C^{\prime}$, their sum can again depart from $1$,
and in addition we may find%
\begin{equation}
p_{A^{\prime}}^{u\rightarrow d}+p_{B^{\prime}}^{u\rightarrow s}+p_{C^{\prime}%
}^{u\rightarrow b}\neq p_{A}^{u\rightarrow d}+p_{B}^{u\rightarrow s}%
+p_{C}^{u\rightarrow b}\,.
\end{equation}
In other words, the apparent tension with CKM unitarity may vary across
different `inconsistent' datasets $A$, $B$, $C$ or $A^{\prime}$, $B^{\prime}$,
$C^{\prime}$ (inconsistent in the sense of not arising from the same
hidden-variables distribution). Of course, normal statistical fluctuations and
experimental errors will also vary across experiments, so any apparent
fluctuating tension with CKM unitarity would need to have sufficiently high
statistical significance for it to be regarded as a real physical effect. On
this basis, we suggest that available datasets be reexamined for possible
evidence that the Cabibbo angle anomaly, for example, shows a significant variation.

Second, our approach suggests that tensions with CKM unitarity could ease if a
way were found to measure all three probabilities $p_{A}^{u\rightarrow d}$,
$p_{A}^{u\rightarrow s}$, $p_{A}^{u\rightarrow b}$ in a single experiment $A$,
so as to make a `consistent' dataset (drawn from the same hidden-variables
distribution). The sum (\ref{AAA=1}) should then be found to equal $1$, to
within standard experimental errors. How this might be done is a question for
future work.

Third, as noted, measurements of individual matrix elements could yield
effective squared values (\ref{modV2}) that vary across experiments,
potentially explaining the reported inconsistency between different
measurements of $\left\vert V_{us}\right\vert $ \cite{Criv23,PDG 2024,Kirk26}.
Furthermore, instead of attempting to resolve such inconsistencies, it might
prove more insightful to search for further evidence thereof.

\section{Towards a mechanism for Born violations}

If we take seriously the possibility that reported flavour mixing anomalies
might be caused by Born-rule violations, we need to consider why such
violations should occur specifically for flavour mixing phenomena and not more
broadly in particle physics (for example, in differential scattering cross
sections $d\sigma/d\Omega$, where the Born rule requires $d\sigma
/d\Omega\propto\left\vert \mathcal{M}\right\vert ^{2}$ with $\mathcal{M}$ the
Feynman amplitude \cite{VV2}). The Bell model employed in this paper assumes
an initial distribution $\rho(\boldsymbol{\uplambda})$ of hidden variables
$\boldsymbol{\uplambda}$, but does not itself provide a mechanism to explain why
$\rho(\boldsymbol{\uplambda})$ can be in nonequilibrium only for certain systems
and not others. De Broglie-Bohm pilot-wave theory provides a general
hidden-variables model applicable to quantum field theory (written in a
preferred rest frame and in the temporal gauge) \cite{EMP25}. Any system with
wave function (or functional) $\psi(q,t)$ has a hidden evolving configuration
$q(t)$, which determines the outcomes of measurements \cite{OREP}. The
statistical predictions agree with quantum theory for ensembles with Born-rule
densities $\rho(q,t)=\left\vert \psi(q,t)\right\vert ^{2}$. It might be asked
what the origin of flavour mixing Born violations could be in such a
framework. In fact, pilot-wave theory permits Born violations ($\rho
(q,t)\neq\left\vert \psi(q,t)\right\vert ^{2}$) in three distinct ways.
However, relating these to flavour mixing anomalies remains a challenge
\cite{AV27}. We shall comment on each in turn.

\subsection{Relic nonequilibrium in the dark sector}

If we understand the Born rule as arising from a dynamical process of quantum
relaxation, $\rho(q,t)\rightarrow\left\vert \psi(q,t)\right\vert ^{2}$ (on a
coarse-grained level) \cite{AV91a,VW05,Colin12,TRV12,ACV14,AV20}, then
numerical studies of the relaxation timescale \cite{TRV12} show that
laboratory degrees of freedom will have already reached equilibrium long ago,
soon after the big bang \cite{AV92,AV96,AV10}. Furthermore, according to
pilot-wave theory, at least in its standard form (and neglecting gravitation),
once equilibrium is reached any further transformations or reactions will
inevitably produce equilibrium systems only. Thus, for example, neutrinos
created today in a nuclear reactor are expected to obey the Born rule.

However, cosmological particles that decoupled at very early times could
conceivably have escaped complete relaxation and still show Born violations
today \cite{AV07,UV15}. Such nonequilibrium particles could be abundant in our
universe and perhaps form a significant component of dark matter---for
example, as relic gravitinos \cite{UV15}, potentially giving rise to anomalous
line spectra for dark-matter annihilation or decay \cite{UV20}. Now,
interactions can transfer nonequilibrium from one field or particle species to
another \cite{UV15}. Therefore, relic nonequilibrium in a hidden or dark
sector, with some degree of coupling to the standard-model sector, could in
principle generate Born violations in standard-model processes (perhaps above
a certain energy scale). Such a model would have to explain why flavour mixing
in particular is affected, and not particle physics processes more generally.

\subsection{Regularised dynamics of bosonic fields}

The pilot-wave velocity equation for evolving configurations $q(t)$ requires
regularisation at nodes of the wave function---at least for bosonic fields,
whose velocities are given by functional phase gradients, which diverge at
$\psi=0$. For example, a scalar field $\phi$, with a guiding wave functional
$\Psi\lbrack\phi,t]$, has a de Broglie velocity $\partial\phi/\partial
t=\delta S/\delta\phi$ where $S=\operatorname{Im}\ln\Psi$ (and similarly for
the electromagnetic and non-Abelian gauge fields of the standard model)
\cite{EMP25}.

Regularisation can be achieved by smearing the velocity field in configuration
space, with a narrow regularising function $\mu(q)$, resulting in a smearing
of the equilibrium Born rule. Furthermore, if we allow a time-dependent
regularising function $\mu(q,t)$, Born violations $\rho\neq\left\vert
\psi\right\vert ^{2}$ can be created from an initial Born-rule state
\cite{TransP14,AnnFond24}. This suggests that Born violations could occur in
short-timescale processes, motivating proposed tests of the Born rule at
high-energy colliders, for example with photons from top-quark decay
(timescale $\sim10^{-25}\ \mathrm{s}$) \cite{VV1}. However, again, such a
model would have to explain why flavour mixing in particular is affected. We
might for instance take $\mu(q,t)$ to be time-dependent only for degrees of
freedom relevant to weak interactions (assuming that $\mu$ factorises over
configuration space), but in the presence of interactions and entanglement the
resulting Born violations are likely to spread to other degrees of freedom as well.

\subsection{Quantum gravity and extra dimensions}

In canonical quantum gravity \cite{DeW67,Rov04,Kief12}, a semiclassical
expansion of the Wheeler-DeWitt equation predicts small quantum-gravitational
corrections to the effective Hamiltonian for a quantum field propagating on a
classical spacetime background \cite{KS91,KMS94,BKK16}. The corrections
include both Hermitian and non-Hermitian terms. The latter arise for a
time-dependent background and/or a time-dependent (uncorrected) field
Hamiltonian. Most workers drop the non-Hermitian terms, since they violate
probability conservation in standard quantum mechanics. In pilot-wave theory,
in contrast, probability is still conserved and non-Hermitian terms simply
render the Born rule unstable, again generating Born violations $\rho
\neq\left\vert \psi\right\vert ^{2}$ from an initial Born-rule state
\cite{AV21,AV23}. This may yield anomalies in late-time Hawking radiation from
exploding primordial black holes \cite{AV21,AV23}, in part motivating an
experimental test of the Born rule in space \cite{Ahm24}.

Such effects are significant only at the Planck scale and may thus seem
irrelevant to flavour mixing at currently accessible energies. The energy
scale of quantum gravity can, however, be greatly reduced in the presence of
large extra dimensions. A spacetime of dimension $D=4+n$, with $n$ additional
(compactified) spatial\ dimensions in which gravity alone propagates, can
yield a fundamental Planck scale $M_{D}\sim1\ \mathrm{TeV}$ much smaller than
the usual reduced Planck mass $M_{\mathrm{P}}\sim10^{18}\ \mathrm{GeV}$ (where
$M_{\mathrm{P}}^{2}=M_{D}^{2+n}V_{n}$ for a compactification volume $V_{n}$)
\cite{ADD98}. Such models can enable significant graviton emission in
collisions at the $\mathrm{TeV}$ scale, and even the potential production of
microscopic black holes in collisions at higher energies \cite{Ratt06}. So
far, experiments at colliders have yielded lower bounds $M_{D}\gtrsim
5-10\ \mathrm{TeV}$ (approximately) \cite{PDG 2024}. In a pilot-wave theory of
quantum gravity with $n$ additional dimensions, for an appropriate
semiclassical limit we expect to find non-Hermitian corrections and an
unstable Born rule at the energy scale $M_{D}$---which is still orders of
magnitude above the energy scales of experiments showing flavour mixing
anomalies. Whether or not such anomalies may nevertheless be understood by one
of the mechanisms outlined here, perhaps in some modified form, is a question
for future research.

\section{Conclusion}

We have argued that flavour mixing anomalies could be an indication of new
physics in which the Born rule is violated. We have extended the Bell model of
two-state systems to a general class of nonequilibrium hidden-variables
distributions, and we have shown how it predicts corrections to the Born rule
for oscillating neutrinos in a two-flavour approximation. We have also
discussed quark flavour mixing in terms of hidden variables, employing general
model-independent arguments. We have suggested three tentative mechanisms that
may generate Born violations at accessible energies, though relating these
mechanisms specifically to flavour mixing is a challenge for future work. It
would also be useful to develop a Bell-type model for three-state systems, in
order to treat three-flavour neutrino systems more precisely.

For both neutrino and quark flavour mixing, a hidden-variables perspective
suggests that Born violations could show a contingent variation from one
experiment to another (though whether this will actually occur depends on
details of the underlying model or mechanism). Such contingency, or variation
across experiments, may play a role in explaining some of the reported
anomalies and inconsistencies.

We have proposed a reappraisal of available experimental data on flavour
mixing. A preliminary fit to the simplest nonequilibrium model, with one
additional parameter $a_{3}$, has already been carried out for neutrino
oscillations as observed at the Daya Bay reactor neutrino experiment, yielding
the limits (\ref{68pc}) at 68\% confidence and the lower bound (\ref{95pc}) at
95\% confidence \cite{VV3}. More detailed and extensive fits are needed,
however, including a search for anomalous oscillation frequencies, which are
predicted to be integer multiples of the quantum frequency (in a two-flavour
approximation). It may also be insightful to reconsider data across different
experiments, in a search for possible evidence that Born violations can be
contingent or experiment-dependent. Such contingency may play a role in
explaining the apparent inconsistencies between different neutrino appearance
and disappearance experiments (such as MiniBooNE and MicroBooNE). For quark
flavour mixing, the suggested contingency implies that reported tensions could
vary across sets of experiments designed to test CKM unitarity, and moreover
the tensions may ease if all the relevant matrix elements could be measured in
one experiment. Furthermore, such contingency may explain reported
inconsistencies between different measurements of the matrix-element magnitude
$\left\vert V_{us}\right\vert $.

In this paper, we have focussed on reported anomalies related to neutrino
oscillations and to measurements of the CKM matrix. There are, however, other
and possibly related anomalies in particle physics \cite{Criv24}, whose
explanation could also potentially lie in Born violations---which can affect
both decay rates and differential scattering cross sections
\cite{AnnFond24,VV1,VV2}. Notable examples include anomalies in branching
ratios for semitauonic $B$-meson decay ($B\rightarrow D^{(\ast)}\tau^{-}%
\bar{\nu}_{\tau}$), mediated at tree level by the $W$-boson ($b\rightarrow
cW^{-}\rightarrow c\tau^{-}\bar{\nu}_{\tau}$), and with a significance of
about $3.3\sigma$ \cite{HFLAV23}, as well as anomalies in branching fractions
for $B$-meson decays mediated by $b\rightarrow sl^{+}l^{-}$ transitions
(induced by electroweak loop diagrams), with a significance of up to
$3.6\sigma$ \cite{LHCb21}.\footnote{For a review, see Ref. \cite{CrivEPJ23}.}
A recent comprehensive analysis has confirmed a long-standing pattern of
discrepancies in the decay $B^{0}\rightarrow K^{\ast0}\mu^{+}\mu^{-}$
(mediated by $b\rightarrow s\mu^{+}\mu^{-}$ transitions) \cite{LHCb26}.
Anomalies have also been reported in differential lepton distributions from
decays $t\bar{t}\rightarrow W^{+}bW^{-}\bar{b}\rightarrow l^{+}\nu
_{l}bl^{\prime-}\bar{\nu}_{l^{\prime}}\bar{b}$ of top-antitop quark pairs
produced in proton-proton collisions at $13\ \mathrm{TeV}$ \cite{ATLAS23},
with one analysis reporting deviations from the standard model exceeding
$5\sigma$ \cite{Banik25}. All of the cited anomalies involve weak
interactions. Why Born violations might affect this sector in particular is,
again, a question for future work.

To conclude, we have argued that reported flavour mixing anomalies might be
explained, not by new particles or new interactions, but by a deformation of
quantum mechanics itself, specifically in the form of Born-rule violations
arising from nonequilibrium distributions of hidden variables. Experimentally,
it remains to be seen what the true cause, or causes, of the reported
anomalies will turn out to be. In the meantime, we may regard high-energy
flavour mixing as a novel testing ground for setting limits on possible
deviations from quantum mechanics and the Born rule \cite{VV3}.

\end{document}